\documentclass[12pt]{article}

\usepackage{newtxtext,newtxmath}

\usepackage{graphicx}

\usepackage[letterpaper,margin=1in]{geometry}

\renewenvironment{abstract}
	{\quotation}
	{\endquotation}

\date{}

\makeatletter
\renewcommand{\fnum@figure}{\textbf{Figure \thefigure}}
\renewcommand{\fnum@table}{\textbf{Table \thetable}}
\makeatother

\usepackage{scicite}

\usepackage{url}

\def\scititle{
	Capturing the phonon-defect interaction with femtosecond electron diffuse scattering
}

\title{\bfseries \boldmath \scititle}

\author{
	Umang~Agarwal$^{1\dagger}$\and
	Erki~Metsanurk$^{2\dagger}$\and
	Zhijiang~Chen$^{1}$\and
    Ling~Wang$^{1}$\and
    Mungo~Frost$^{1}$\and
    Nicholas~J.~Hartley$^{1}$\and
    Fuhao~Ji$^{1}$\and
    Silvia~Pandolfi$^{1}$\and
    Alexander~H.~Reid$^{1}$\and
    Peihao~Sun$^{3}$\and
    Xiaozhe~Shen$^{1}$\and
    Yongqiang~Wang$^{4,5}$\and
    Xijie~Wang$^{8,9}$\and
    Siegfried~Glenzer$^{1}$\and
    Alfredo~A.~Correa$^{6}$\and
    Artur~Tamm$^{7\ast}$\and
    Mianzhen~Mo$^{1{\ast\ast}}$\and
	\small$^{1}$SLAC National Accelerator Laboratory, Menlo Park, CA, USA.\and
	\small$^{2}$Department of Physics and Astronomy, Uppsala University, Uppsala, Sweden.\and
    \small$^{3}$Department of Physics and Astronomy, Università degli Studi di Padova, Padova, Italy\and
    \small$^{4}$Center for Integrated Nanotechnologies, Los Alamos National Laboratory, Los Alamos, NM, USA\and
    \small$^{5}$Materials Science and Technology Division, Los Alamos National Laboratory, Los Alamos, NM, USA\and
    \small$^{6}$Quantum Simulations Group, Lawrence Livermore National Laboratory, Livermore, CA, USA\and
    \small$^{7}$Institute of Physics, University of Tartu, Tartu, Estonia\and
    \small\shortstack[c]{%
      $^{8}$Faculty of Physics, University of Duisburg-Essen\\
      \& Research Center Chemical Sciences and Sustainability, Duisburg, Germany%
    }\and
    \small$^{9}$Department of Physics, TU Dortmund University, Dortmund, Germany\and
    \small$^\ast$Corresponding author. Email: artur.tamm@ut.ee\and
    \small$^{\ast\ast}$Corresponding author. Email: mmo09@slac.stanford.edu\and
	\small$^\dagger$These authors contributed equally to this work.
}

\begin{document}

\maketitle

\begin{abstract} \bfseries \boldmath
Scattering of lattice vibrations by static defects is a fundamental process that governs energy transport in crystalline materials.
Yet direct observation of how individual phonons interact with defects has remained elusive, requiring femtosecond resolution of their dynamics in momentum space.
Here, we report ultrafast electron diffuse scattering measurements unveiling phonon--defect interactions in femtosecond laser-excited tungsten containing implanted point defects.
We resolve nonequilibrium phonon dynamics in both time and momentum space and observe large-wavevector phonons scattering into smaller-wavevector modes of the same frequency.
This redistribution conserves energy but not crystal momentum, directly revealing the two-phonon elastic scattering channel opened by defects.
Molecular dynamics simulations reproduce our observations, providing microscopic insight into defect-mediated phonon scattering and its role in controlling energy transport in defective materials.
\end{abstract}

\noindent
Real crystalline materials rarely exhibit a perfect lattice and often contain a hierarchy of defects: vacancies, interstitials, impurities, dislocations, and nanoscale clusters.
These defects can scatter phonons, the quantized lattice vibrations that carry heat in many materials, thereby reducing phonon lifetimes and suppressing lattice thermal conductivity~\cite{Klemens1955, Callaway1959}.
This has broad implications across various technological fields, including electronic devices~\cite{Cahill2003, Cahill2014}, thermoelectrics~\cite{Snyder2008, Jiang2021}, and nuclear materials~\cite{Hurley2022, Snead2005, Hu2017}.
In all such contexts, where defects may be either unavoidable or deliberately engineered, progress requires understanding the nature and relative strength of phonon--defect interactions.

Nearly a century ago, Klemens developed a seminal theory describing how a static defect could scatter a phonon into another mode with the same energy but a different wavevector~\cite{Klemens1955, Hanus2021}.
This process differs fundamentally from anharmonic phonon scattering in a pristine crystal, which involves at least three phonons and must conserve both energy and crystal momentum (up to a reciprocal lattice vector).
A static defect breaks the translational symmetry of the lattice and relaxes the crystal-momentum conservation constraint, opening an additional two-phonon elastic scattering channel.
The new defect contribution adds to intrinsic scattering under Matthiessen's rule, so the total phonon scattering rate is expected to increase~\cite{Callaway1959, Feng2015}.
Indeed, inelastic scattering experiments~\cite{Fultz2010, Delaire2009, Rennie2018} and atomistic simulations~\cite{Feng2015, Sun2020} have shown broader phonon peaks and shorter lifetimes in defective crystals.
Despite these signatures of enhanced scattering, direct observation of the long-predicted two-phonon process has remained elusive.
Resolving this elastic transfer between modes requires probing phonon dynamics in momentum space with femtosecond time resolution.

Recent advances in ultrafast pump-probe diffuse scattering with X-ray and electron probes have made it possible to track phonon dynamics across the Brillouin zone~\cite{Trigo2010, Trigo2013, Lindenberg2017, Chase2016, Filippetto2022}. 
In these experiments, a femtosecond laser pulse excites electrons, creating a nonequilibrium state in which the electrons are hot while the lattice remains comparatively cool. 
The excited electrons then transfer energy to selected phonon modes through electron--phonon coupling, producing a nonequilibrium phonon population that subsequently relaxes toward thermal equilibrium. 
This evolution can be tracked in momentum space through changes in the diffuse scattering intensity between diffraction peaks. 
In pristine crystals, such measurements have resolved electron--phonon and phonon--phonon scattering~\cite{Teitelbaum2018, Stern2018, Durr2021, Maldonado2020, Mo2024}, making them a promising probe of phonon--defect interactions.

In the present work, we demonstrate that the ultrafast electron diffuse scattering (UEDS) technique can directly probe how irradiation-induced point defects scatter phonons. 
We selected tungsten as a model system, because of its unusually weak phonon--phonon scattering and strongly momentum-dependent electron--phonon coupling~\cite{Chen2019a, Chen2019b, Mo2024}. 
Together, these properties provide an excellent opportunity to generate long-lived nonequilibrium phonon populations and isolate defect-mediated scattering from intrinsic anharmonic processes. 
By introducing a controlled population of lattice defects through helium implantation, we find that the resulting disorder reshapes and accelerates phonon relaxation toward thermal equilibrium.
Our measurements, combined with atomistic simulations, reveal that the initially excited large-wavevector longitudinal phonons directly scatter into smaller-wavevector phonons of the same energy.
These results provide evidence of the two-phonon elastic scattering channel enabled by the relaxation of crystal momentum conservation in defective crystals.

\section*{Experimental Setup}\label{sec2}
We measured time-resolved electron diffuse scattering from helium-irradiated tungsten (W--He) at the Mega-Electronvolt Ultrafast Electron Diffraction (MeV-UED) facility at SLAC.
The sample was a free-standing, \(50~\mathrm{nm}\) thick, (001)-oriented single-crystal tungsten film.
It was irradiated at room temperature with \(20~\mathrm{keV}\) helium ions to a fluence of \(1.5 \cdot 10^{16}~\text{ions}/\mathrm{cm^2}\), producing an estimated peak retained helium concentration of \(0.6~\mathrm{at.\%}\) and initial damage of up to 0.15 displacements per atom (fig.~\ref{fig:DPA_Sim})~\cite{methods}.
Some defects recombine, leaving vacancies and small vacancy clusters that can trap mobile helium atoms to form stable He--vacancy complexes (Supplementary Text). 
These dispersed defects act as elastic phonon scattering centers while leaving the tungsten lattice largely crystalline.
We modeled this defect population using baseline concentrations of \(0.6~\mathrm{at.\%}\) helium and \(1.5~\mathrm{at.\%}\) vacancies (Supplementary Text and fig.~\ref{fig:different_concentration_excitations}).

Figure~\ref{fig1}A illustrates the pump-probe configuration, similar to that used in our previous study of pure tungsten films~\cite{Mo2024}.
The sample was excited using 400~nm, 70~fs laser pulses at an incident fluence of \(5~\mathrm{mJ}/\mathrm{cm}^2\), and the resulting phonon dynamics were tracked with 3.7~MeV, 100~fs electron probes~\cite{methods}.
The estimated peak lattice temperature was approximately \(385~\mathrm{K}\) (fig.~\ref{fig:TTM-DWF})~\cite{methods}, lower than the \(525~\mathrm{K}\) reached in pure W under comparable excitation conditions~\cite{Mo2024}.
This difference in lattice heating was accounted for by normalizing W--He and pure-W signals to their respective equilibrium intensities (Supplementary Text and fig.~\ref{fig:3000_vs_2000_excitation}).
The delay time, \(\Delta t\), between the optical pump and electron probe was measured up to \(50~\mathrm{ps}\), with dense sampling near time zero and progressively coarser spacing at later times.
At each delay, 120 pump-probe diffraction patterns were accumulated and averaged to resolve the weak diffuse scattering signal.
Figure~\ref{fig1}B shows the total intensity ($I$) difference pattern at \(\Delta t=1~\mathrm{ps}\), revealing diffraction peak attenuation and enhanced diffuse scattering ($I_D$) between the peaks.
The slight asymmetry between the diagonal directions is due to a residual sample tilt about the [100] axis (Supplementary Text and fig.~\ref{fig:supp_same_order_intensity} to fig.~\ref{fig:supp_bz_polarization}).

\section*{Diffuse scattering in a defective crystal}
We quantify defect-mediated phonon scattering in momentum space by first relating the measured diffuse scattering intensity to the underlying phonon population dynamics.
For an ideal crystalline thin film, diffuse scattering of high-energy electrons can be approximated as kinematic scattering from single phonons.
The diffuse intensity is then expressed as a sum over phonon branches, with each contribution weighted by the squared magnitude of its structure factor.
Although defects complicate this interpretation~\cite{Krivoglaz1996}, the same framework applies here under two approximations. 
First, we treat defects as small perturbations to the ideal crystal, consistent with the phonon linewidths remaining much smaller than their frequencies (Fig.~\ref{fig2})~\cite{methods}.
Second, we separate the measured diffuse intensity into a static contribution from defects and a time-dependent contribution from phonons.
The former has been widely used to characterize defect types, orientations, concentrations, and clustering~\cite{Krivoglaz1969, Dederichs1973, Krivoglaz1996, Kirk2005, Stoller2007, Schwendeman2025}, whereas the latter captures the phonon dynamics of interest here. 
This separation is justified by the relatively small pump-induced lattice temperature rise in W--He, $\Delta T_i \approx 100~\mathrm{K}$~\cite{methods}, which is not expected to appreciably alter the defect microstructure or its associated static diffuse background during the measurement (fig.~\ref{fig:i_vs_delta_i}). 
Under these approximations, we therefore write the diffuse scattering intensity as below:
\begin{equation}
I_D(Q,t) \approx I_1(Q,t) \propto I_{\mathrm{static}}(Q) + \sum_j \frac{\left| F_j(Q) \right|^2}{\omega_j(q)} \left[ n_j(q,t) + \frac{1}{2} \right] 
\label{eq:diffuse_intensity}
\end{equation}

Here $q$ is the reduced wave vector, related to the scattering vector $Q$ by $q=Q-K_Q$, where $K_Q$ is the closest reciprocal-lattice vector to $Q$. 
The factor $F_j(Q) = \sum_s \frac{f_s}{\sqrt{m_s}} e^{-M_s} \left(Q \cdot \epsilon_j\right) e^{-i K_Q \cdot r_s}$ is the one-phonon structure factor, where the sum runs over atoms in the unit cell and $r_s$, $f_s$, $m_s$, $\epsilon_{j}$ and $M_s$ are the atomic position, form factor, mass, phonon polarization vector and Debye--Waller factor, respectively. 
The dynamic intensity is summed over phonon branches $j$, with $\omega_j(q)$ the phonon frequency and $n_j(q,t)$ the average population number.

As the same small temperature rise negligibly affects phonon frequencies and one-phonon structure factors, the time-dependence in Eq.~\ref{eq:diffuse_intensity} mainly reflects pump-induced changes in phonon populations.
The static diffuse contribution then cancels in the difference signal, giving

\begin{equation}
\Delta I_D(Q,\Delta t) \approx \Delta I_1(Q,\Delta t) = I_1(Q,t) - I_1(Q,t=t_{\mathrm{pump}}) \propto \sum_j \frac{\left|F_j(Q)\right|^2}{\omega_j(q)} \Delta n_j(q,\Delta t)
\end{equation}

\section*{Reduced diffuse scattering anisotropy in irradiated tungsten}
In Fig.~\ref{fig3}, we compare the evolution of the diffuse scattering intensity in W--He and pure W following optical excitation. 
The first few picoseconds in both samples show an anisotropic diffuse background concentrated near the intersections between diffraction peaks (H-points), because the strongly momentum-dependent electron--phonon coupling in W transfers hot electron energy preferentially to the largest-wavevector phonon modes. 
At later delays, the diffuse intensity moves away from H and builds around the diffraction peaks ($\Gamma$), as phonon scattering redistributes energy from large- to small-wavevector phonons.

While the overall trends are similar for both systems, some clear differences emerge. 
In pure W, the signatures of momentum-dependent electron--phonon coupling, including the H-point cross-shaped feature at 2~ps (Fig.~\ref{fig3}B) and streaked intensity along $\Gamma$--H direction at 5~ps (Fig.~\ref{fig3}C), persist because phonon--phonon scattering is unusually weak.
In W--He, the diffuse scattering is more isotropic and less structured at comparable delays (Fig.~\ref{fig3}F and G), indicating that helium-induced lattice disorder opens additional defect-mediated pathways that redistribute the anisotropic phonon populations.
Another difference appears at later delays near the diffraction peaks.
In pure W, diffuse intensity builds clearly around these peaks by 50~ps (Fig.~\ref{fig3}D), whereas the corresponding buildup in W--He (Fig.~\ref{fig3}H) is less apparent in the standard difference maps. 
We attribute this reduced visibility to the broader diffraction peaks in W--He and their pronounced early-time attenuation, which together obscure the weaker positive diffuse signal developing nearby.

To separate these overlapping contributions, we examine moving-difference maps that emphasize changes between adjacent time windows (Fig.~\ref{fig3}I to L). 
Because the diffraction-peak dynamics are largely complete by about 5~ps, the \(I(50~\mathrm{ps})-I(5~\mathrm{ps})\) difference more clearly isolates the delayed buildup of small-wavevector diffuse scattering around the diffraction peaks (Fig.~\ref{fig3}L). 
These maps also reveal a geometric distinction between the two diagonal directions in the figures.
In both the \(I(5~\mathrm{ps})-I(2~\mathrm{ps})\) and \(I(50~\mathrm{ps})-I(5~\mathrm{ps})\) panels (Fig.~\ref{fig3}K and L), the H-point signal decays strongly along the [100] direction, whereas the corresponding decay is much weaker along the perpendicular direction.
This contrast is particularly clear in the full experimental maps (fig.~\ref{fig:experiment_combined_differentialimage}).
The directional asymmetry is consistent with a small residual sample rotation about the [100] axis, which causes the region along the perpendicular direction to sample wavevectors away from the nominal $\Gamma$--H path (Supplementary Text and fig.~\ref{fig:supp_same_order_intensity} to fig.~\ref{fig:supp_bz_polarization}).
We therefore focus on wavevectors near the [100] axis in W--He for quantitative comparison with pure W.

Our atomistic simulations~\cite{methods} reproduce the main features of the measured diffuse scattering dynamics.
We modeled laser-excited pure W and W--He using molecular dynamics with a machine-learning W--W interatomic potential~\cite{Wood2017}, established W--He/He--He potentials~\cite{Beck1968a, Juslin2013}, and EPH electron--phonon coupling~\cite{usereph2018}. 
Transient diffuse-scattering patterns were calculated directly from the resulting atomic trajectories.
In the EPH formalism, spatially correlated stochastic forces generate wavevector- and polarization-dependent energy transfer between electrons and lattice modes, capturing the preferential early excitation of large-wavevector phonons~\cite{Tamm2018}.
The simulations reproduce the reduced anisotropy in W--He, suggesting that helium-induced disorder opens additional defect-mediated scattering pathways.

\section*{Branch- and wavevector-dependent effects of defects on phonon dynamics}
The enhanced scattering in W--He leaves open whether defects affect phonon modes uniformly or preferentially couple particular modes.
We address this question by tracking the transient diffuse intensity along the $\Gamma$--H path ($\xi=0$ at $\Gamma$, $\xi=1$ at H).
In W, this direction samples one longitudinal acoustic (LA) branch and two degenerate transverse acoustic (TA) branches (Fig.~\ref{fig2}A).
The LA branch is of particular interest because its dispersion is nonmonotonic. 
Its frequency peaks near $\xi=0.6$ and then decreases toward H, where it nearly matches the frequency at $\xi=0.4$.
We therefore expect defects to elastically scatter the strongly excited phonons near H into mid-zone LA modes ($0.4\leq\xi\leq0.6$) (Fig.~\ref{fig2}A).
By contrast, the TA frequency increases monotonically toward H, leaving no mid-zone TA modes at frequencies comparable to those near H.
Two complementary reciprocal-space cuts (Fig.~\ref{fig1}B) probe these branches with different weights set by $\lvert\mathbf{Q}\cdot\boldsymbol{\epsilon}_{j}\rvert^{2}$ in the one-phonon structure factor.
The $\Gamma_{200}$--$\mathrm{H}_{300}$--$\Gamma_{400}$ line, $Q=(h,0,0)$ with $2\leq h\leq4$, isolates the LA response and is referred to below as the LA path.
The $\Gamma_{200}$--$\mathrm{H}_{210}$--$\Gamma_{220}$ line, $Q=(2,k,0)$ with $0\leq k\leq2$, probes a predominantly TA response with a smaller LA contribution and is referred to as the TA+LA path.

Figure~\ref{fig4} shows the temporal evolution of $\Delta I_D(Q,\Delta t)$ in pure W and W--He along the LA and TA+LA paths~\cite{methods}.
Each transient is averaged over the interval shown in its panel.
In both mid-zone LA intervals ($2.4\leq h\leq2.6$ and $3.4\leq h\leq3.6$), the intensity rises similarly in pure W and W--He for the first 2~ps (Fig.~\ref{fig4}A and B).
In W--He, it then continues to rise, peaks near 5~ps, and then decays, producing an overshoot absent in pure W.
Near the H point, in the LA interval centered on $\mathrm{H}_{300}$ ($2.9\leq h\leq3.1$), both samples exhibit an overshoot at about 2~ps, but the intensity subsequently decays faster in W--He (Fig.~\ref{fig4}C).
These trends suggest that in W--He, mid-zone LA modes gain additional energy as modes near H lose energy more rapidly.
By contrast, in the mid-zone TA+LA interval ($0.4\leq k\leq0.6$), the intensity in W--He tracks that in pure W for the first 3~ps and then falls below it (Fig.~\ref{fig4}D).
This response shows no comparable influx of energy from modes near H.

The simulations generally reproduce the measured transients both in the wavevector intervals shown in Fig.~\ref{fig4} and in additional intervals along the LA and TA+LA paths (fig.~\ref{fig:extra_points_time_resolved_diffuse_intensity}).
Deviations in some intervals may reflect differences between the actual electron--phonon coupling and that described by our EPH model parametrization for W.
Importantly, the simulations reproduce the new mid-zone LA overshoots in W--He and show that their amplitude increases systematically with the number of defects (Fig.~\ref{fig4}E).
Adding He at fixed vacancy concentration, however, has little effect on the overshoot, suggesting that vacancies and vacancy clusters dominate at the He concentrations studied.
By contrast, the overshoot is sensitive to the underlying W--W interaction model.
As shown in Fig.~\ref{fig4}F, the overshoot is reproduced only with the machine-learned SNAP W--W potential, whereas empirical W--W potentials~\cite{Ackland1987, Mason2017}, which produce stronger intrinsic phonon--phonon damping, yield a largely monotonic intensity rise.
Together, experiment and simulation provide evidence that defects elastically scatter phonons initially excited near H into mid-zone LA modes.

\section*{Isolating phonon--defect scattering with a single-mode excitation}
The mid-zone LA signal along $\Gamma$--H reflects the combined effects of excitation by hot electrons through electron--phonon coupling and energy transfer from phonons near H through defect scattering.
To isolate the defect-mediated contribution, we performed EPH-MD simulations without a laser pulse.
As a representative example, we excited only a longitudinal H-point mode along [100].
All other phonon modes and the electrons were initially at 0~K.
Elastic scattering from defects transfers energy from the excited mode to other modes on the isofrequency contours shown in Fig.~\ref{fig5}A.
The circular contour passes through $Q=(2.4,0,0)$, a point within the interval measured in Fig.~\ref{fig4}A.
Within a few picoseconds, the defect-containing lattice develops pronounced diffuse intensity along these contours (Fig.~\ref{fig5}B). 
The redistribution is not uniform, but preferentially populates modes with similar propagation directions and polarizations. 
This structured pattern is absent in pure W, which exhibits only a weaker background arising primarily from electron--phonon-mediated energy transfer (Fig.~\ref{fig5}C).

The time-dependent intensities further reveal how defect-mediated scattering alters the relaxation dynamics. 
In pure W, where intrinsic phonon--phonon scattering is weak, energy from the initially excited H-point mode is redistributed primarily through the electronic subsystem.
Because electron--phonon coupling is weaker at intermediate wavevectors than at H, the intensities at $Q=(2.4,0,0)$ and $(0,2.4,0)$ rise slowly, whereas the H-point signal along $[010]$, at $Q=(0,3,0)$, exhibits an overshoot (Fig.~\ref{fig5}D).
These dynamics resemble those observed in pure W following laser excitation.
With defects, rapid two-phonon elastic scattering instead transfers energy directly into other equal-frequency modes, producing pronounced transient overshoots, including at $Q=(2.4,0,0)$. 
Phonon linewidth calculations support the strength of this scattering channel (Fig.~\ref{fig2}B).
At H, the linewidth increases from 4.6~GHz in pure W~\cite{Mo2024} to 70~GHz with $1.5~\mathrm{at.}\%$ vacancies.
The latter value is 2.3 times the electron--phonon linewidth at the same wavevector~\cite{Mo2024}, indicating that defect-mediated scattering dominates at H.
The overshoots subsequently decay as phonons exchange energy with the rest of the lattice through electron--phonon and anharmonic phonon--phonon scattering.

\section*{From picosecond phonon dynamics to macroscopic heat transport}
Together, the $\Gamma$--H measurements and single-mode MD simulations provide a consistent microscopic picture of defect-mediated phonon redistribution. 
Immediately after optical excitation, momentum-dependent electron--phonon coupling preferentially populates large-wavevector LA and TA modes near H, producing a highly nonequilibrium phonon distribution. 
In pure W, subsequent redistribution is limited by weak anharmonic phonon--phonon scattering, with three-phonon processes constrained by both energy and crystal-momentum conservation. 
In W--He, defects relax the crystal-momentum conservation constraint, opening an additional elastic scattering channel between phonons of the same frequency but different wavevectors.
This mechanism is particularly effective for LA phonons along $\Gamma$--H, because their nonmonotonic dispersion permits elastic scattering from near H into mid-zone modes, producing the overshoots observed at $2.4\leq h\leq2.6$ and $3.4\leq h\leq3.6$ (Fig.~\ref{fig4}A and B).
Increasing the defect density enhances the mid-zone LA overshoots, whereas stronger intrinsic phonon--phonon scattering suppresses their buildup by redistributing energy before it can accumulate in these modes (Figs.~\ref{fig4}E and F). 
In contrast, the monotonic TA dispersion along $\Gamma$--H provides no direct elastic pathway from modes initially excited near H to mid-zone TA modes.
In W--He, these TA modes instead lose energy to equal-frequency modes beyond $\Gamma$--H that electrons excite more weakly, lowering the mid-zone TA+LA intensity (Fig.~\ref{fig4}D).

The timing of the measured transients provides further support for this mechanism. 
The intensity averaged around $\mathrm{H}_{300}$ peaks near 2~ps, before the new mid-zone LA overshoots emerge near 5~ps, consistent with an initial buildup of phonons near H that drives elastic scattering into other equal-frequency modes.
Even though the scattering from defects is strong, the H-point population still builds up and overshoots similarly to pure W, but decays slightly faster.
This is mainly because defect scattering leads to rapid equilibration within a limited set of modes, whereas anharmonic phonon--phonon scattering redistributes energy throughout the whole reciprocal space.
The single-mode simulations reveal another destination on the (001) plane for this energy: the four-lobed portion of the isofrequency contour (Fig.~\ref{fig5}A and B). 
Under laser excitation, however, electron--phonon coupling already populates modes along these lobes, making the additional contribution from defect scattering difficult to distinguish. 
In contrast, mid-zone LA modes are weakly excited by electrons, allowing the defect-induced overshoots to stand out.

The consequences of defect-mediated scattering extend far beyond the picosecond phonon dynamics observed here, and can influence the heat transport at the macroscopic scale. 
To quantify this impact, we calculated the lattice thermal conductivity using the equilibrium Green--Kubo approach and the same SNAP W--W potential that reproduces the measured phonon dynamics~\cite{methods}. 
For pure W, we obtain $\kappa_{\mathrm{L}}=170\pm17~\mathrm{W\,m^{-1}\,K^{-1}}$ in the absence of electron--phonon scattering (Supplementary Text and table~\ref{tab:ltc}). 
Introducing $1.5~\mathrm{at.\%}$ vacancies reduces this value by approximately a factor of 23, accompanied by a 17-fold increase in phonon linewidths. 
This strong sensitivity to lattice disorder underscores the importance of capturing phonon--defect interactions.

The scattering pathways identified here offer new possibilities for engineering heat transport through controlled lattice disorder.
By combining tailored defect structures with engineered phonon dispersions, it may become possible to favor specific scattering mechanisms, selectively suppress heat-carrying phonons, or direct nonequilibrium energy into desired phonon populations. 
Such control could guide the design of thermoelectric materials, where reducing lattice thermal conductivity while preserving electronic transport is essential~\cite{Biswas2012, Jiang2021}, and high-entropy alloys, where local chemical disorder strongly influences phonon scattering~\cite{Turner2022}. 
Future advances in the momentum resolution of MeV-UED, together with complementary time-resolved X-ray diffuse scattering, could extend this approach to more complex defect structures and chemically disordered materials~\cite{Kozina2017}, opening a path toward the targeted control of phonon-mediated heat transport.

\newpage
\section*{Figures}

\begin{figure}[!htb]
\includegraphics{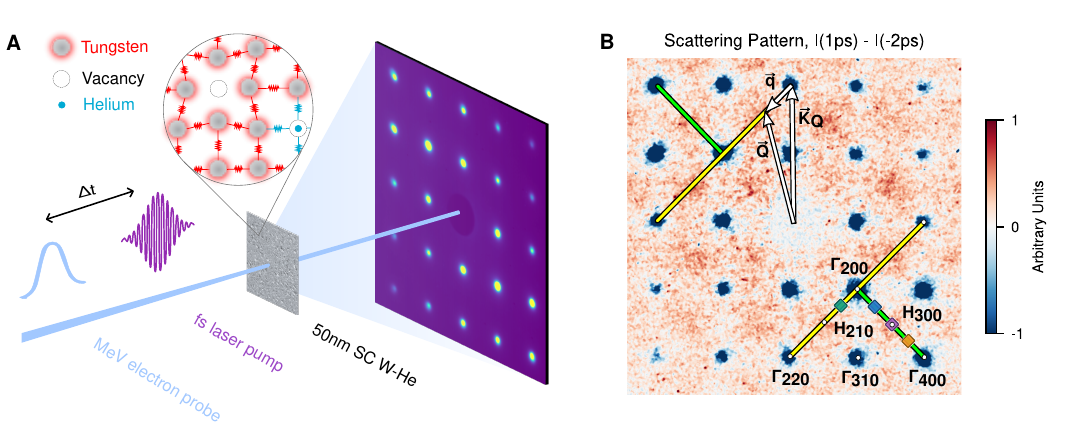}
\caption{\textbf{Ultrafast electron diffuse scattering of helium-implanted tungsten.}
(\textbf{A})~Schematic of the UEDS experimental geometry. A 400~nm, 70~fs, $5~\mathrm{mJ}/\mathrm{cm}^2$ optical pump and 3.7~MeV, 100~fs electron probe are incident on a 50~nm thick single-crystal W--He film. The resulting electron diffraction pattern corresponds to a (001)-oriented film, slightly rotated about the [100] direction.
(\textbf{B})~Measured scattering difference pattern computed as $I(1\,\text{ps}) - I(-2\,\text{ps})$, where $-2$\,ps is a pre-pump reference frame. Negative intensity (blue) at $\Gamma$ points reflects attenuated diffraction peaks due to the Debye-Waller effect. Positive intensity (red) encodes the non-equilibrium phonon population generated by femtosecond laser excitation.
Yellow lines indicate four equivalent high-symmetry lines along the TA+LA path. Green lines indicate two equivalent high-symmetry lines along the LA path.
Along the LA path, $Q=(h,0,0)$, the blue ($2.4\leq h\leq2.6$), orange ($3.4\leq h\leq3.6$), and purple ($2.9\leq h\leq3.1$) regions mark the intervals averaged in Fig.~\ref{fig4}A to C, respectively.
Along the TA+LA path, $Q=(2,k,0)$, the teal region marks the interval $0.4\leq k\leq0.6$ averaged in Fig.~\ref{fig4}D.
The scattering vector satisfies $Q = q + K_Q$, where $q$ is defined relative to the nearest $\Gamma$ point and $K_Q$ is the corresponding reciprocal lattice vector. All intensities are in arbitrary units.}
\label{fig1}
\end{figure}

\begin{figure}[htp!]
\centering
\includegraphics{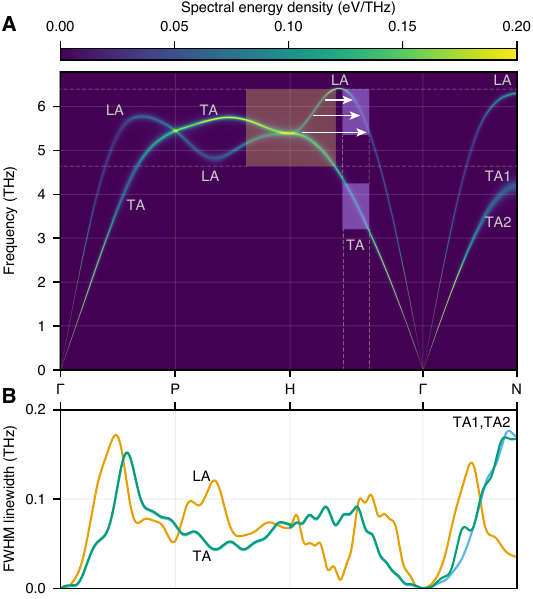}
\caption{\textbf{Equilibrium phonon properties of W-1.5\%vac.} (\textbf{A}) Phonon spectral energy density on the high symmetry lines at 300~K. The highlighted yellow region encompasses phonon modes that get most strongly excited after a laser pulse due to electron--phonon coupling. The horizontal dashed line extensions from that region show the limits where phonon--defect scattering can transfer the excess energy. The light purple rectangles denote the two target regions analyzed in the text with the arrows indicating the direct energy transfer via phonon--defect scattering. (\textbf{B}) Phonon linewidths which correspond to the full widths of the peaks of the energy density spectrum in (A) at each q. LA denotes the longitudinal acoustic mode, TA the two degenerate transverse acoustic modes, TA1 and TA2 the non-degenerate transverse acoustic modes.}
\label{fig2}
\end{figure}

\begin{figure}[htp!]
\includegraphics{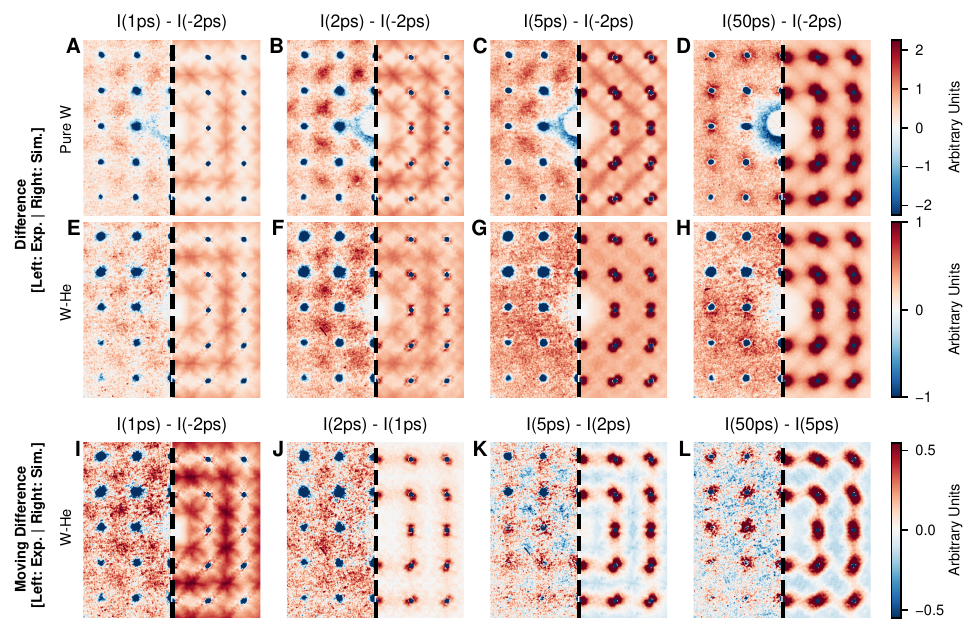}
\caption{\textbf{Time-resolved total intensity difference patterns for W--He and pure W.} (\textbf{A} to \textbf{H}) Snapshots of the total intensity difference patterns, $I(t) - I(-2\,\text{ps})$, recorded experimentally (left) and reproduced by MD simulations (right), at pump-probe delays of 1, 2, 5, and 50\,ps after laser excitation, for pure tungsten (Pure W, top row) and helium-implanted tungsten (W--He, middle row). The dashed vertical line separates experimental and simulated halves of each panel. (\textbf{I} to \textbf{L}) Corresponding moving-difference patterns, $I(t_2) - I(t_1)$, between consecutive time points for W--He. All measurements were performed with 3.7\,MeV electrons at a pump fluence of $5~\mathrm{mJ}/\mathrm{cm}^2$. Pure-W and W--He simulations use the SNAP W--W interatomic potential and have final lattice temperatures of $525\,\mathrm{K}$ and $385\,\mathrm{K}$, respectively. W--He simulations were performed at $1.5\%$vac-$0.6\%$He.}\label{fig3}
\end{figure}

\begin{figure}[htp!]
\includegraphics{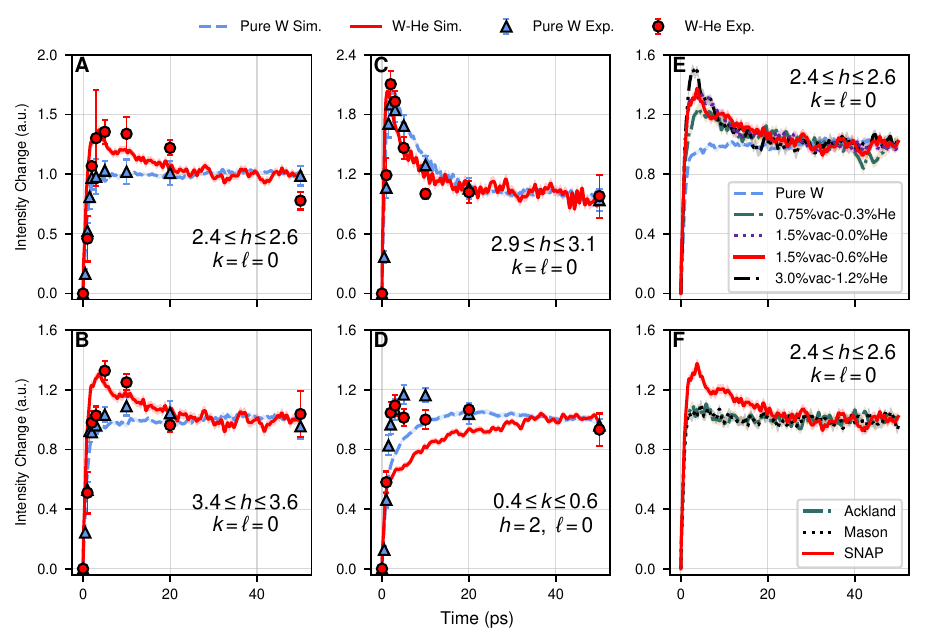}
\caption{\textbf{Defect-mediated scattering of LA phonon populations in W--He.}
\textbf{(A and B)} Measured (symbols) and simulated (lines) $\Delta I_D(Q,\Delta t)$ in pure W (blue) and W--He (red), averaged over $2.4\leq h\leq2.6$ and $3.4\leq h\leq3.6$, respectively, along the LA path, $Q=(h,0,0)$. Coordinates are in reciprocal lattice units.
All transients are normalized to their respective mean late-time equilibrium intensities.
Error bars and shaded bands represent experimental and estimated simulation standard errors of the mean, respectively~\cite{methods}.
Unless otherwise indicated, W--He simulations use the SNAP W--W potential with $1.5~\mathrm{at.\%}$ vacancies and $0.6~\mathrm{at.\%}$ He.
\textbf{(C)} Transients averaged over the LA interval centered on $\mathrm{H}_{300}$ ($2.9\leq h\leq3.1$).
\textbf{(D)} Transients averaged over the mid-zone interval $0.4\leq k\leq0.6$ along the TA+LA path, $Q=(2,k,0)$.
\textbf{(E)} Simulated transients in the same interval as in (A) for the indicated vacancy and He concentrations.
\textbf{(F)} Comparison of W--W interatomic potentials for the same interval as in (A).}
\label{fig4}
\end{figure}

\begin{figure}[htp!]
\centering
\includegraphics{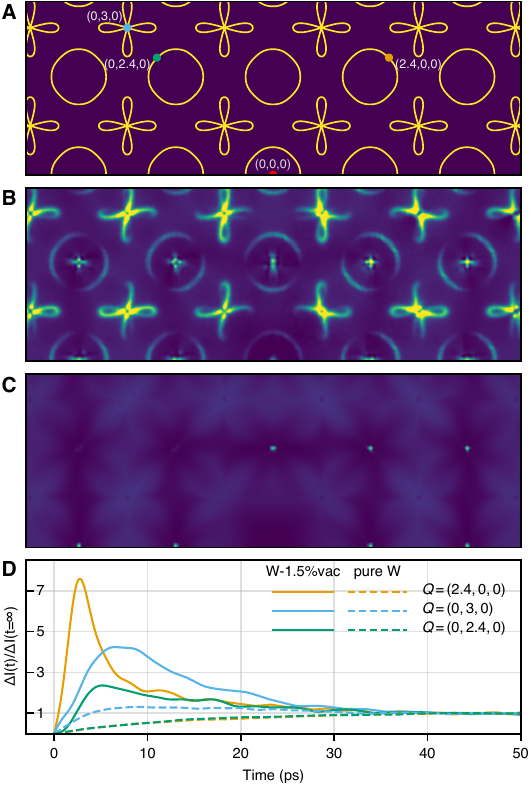}
\caption{\textbf{Diffuse intensity dynamics after a single-mode excitation.} (\textbf{A}) (001) section of the 5.4 THz isofrequency surface in pure W, which corresponds to the frequency of the initially excited single mode. (\textbf{B}) Scattered intensity difference from W-1.5\%vac relative to initial single mode excitation intensity after 5 ps. (\textbf{C}) Same as (B) but for a pure crystal. The asymmetric intensity visible at $\Gamma$-points is due to the initial asymmetric lattice excitation as it increases over time in the excitation direction and reduces in the perpendicular one. (\textbf{D}) Time dependence of the intensity at selected scattering vectors as shown in (A). Solid lines correspond to W with 1.5\% vacancies and dashed lines to pure W. }
\label{fig5}
\end{figure}

\clearpage
\bibliography{w-he}
\bibliographystyle{sciencemag}

\section*{Acknowledgments}
Use of the MeV-UED instrument, operated as part of the LCLS, at SLAC National Accelerator Laboratory, is supported by the U.S. Department of Energy (DOE), Office of Science, Office of Basic Energy Sciences under Contract No. DE-AC02-76SF00515.

\paragraph*{Funding:}
U.S. Department of Energy (DOE) Fusion Energy Sciences under FWP $\#$101242, and U.S. DOE Laboratory Directed Research and Development program at SLAC National Accelerator Laboratory, under contract DE-AC02-76SF00515 (MM).\\
U.S. DOE Fusion Energy Sciences under FWP \#100182, FWP \#100866 and award number DE-SCL0000130 (SG).\\
Estonian Research Council grant (PSG 1170) (AT).\\
Deutsche Forschungsgemeinschaft (DFG, German Research Foundation) through Collaborative Research Centre 1242 (project no.~278162697, project C01, ``Structural Dynamics in Impulsively Excited Nanostructures'') and through Germany's Excellence Strategy (EXC~2033, project no.~390677874, RESOLV) (XJW).\\
Center for Integrated Nanotechnologies, an Office of Science User Facility operated for the U.S. DOE Office of Science.
Los Alamos National Laboratory, an affirmative action equal opportunity employer, is managed by Triad National Security, LLC for the U.S. Department of Energy’s NNSA, under contract 89233218CNA000001 (YW).

\paragraph*{Author contributions:}
M.M. conceived and designed the experimental study.
M.M., Z.C., L.W., M.F., N.J.H., F.J., S.P., A.H.R., P.S., X.S., Y.W., X.J.W., and S.G. participated in the UEDS experiment. 
U.A. and M.M. analyzed the experimental data.
A.T., E.M. and A.A.C. performed and analyzed the molecular dynamics and UEDS simulations. 
U.A., E.M., M.M., and A.T. wrote the manuscript with input from all authors.

\paragraph*{Competing interests:}
The authors declared that they have no competing interests.

\paragraph*{Data, code and materials availability:}
The experimental diffraction patterns for helium-implanted tungsten and the data from the laser-excitation and single-mode simulations are available on Figshare~\cite{WHeFigshare}.
The USER-EPH package used for the molecular dynamics simulations is publicly available~\cite{usereph2018}.

\subsection*{Supplementary materials}
Materials and Methods\\
Supplementary Text\\
Figs. S1 to S11\\
Table S1\\
References \textit{(46-\arabic{enumiv})}\\ 

\newpage

\renewcommand{\thefigure}{S\arabic{figure}}
\renewcommand{\thetable}{S\arabic{table}}
\renewcommand{\theequation}{S\arabic{equation}}
\renewcommand{\thepage}{S\arabic{page}}
\setcounter{figure}{0}
\setcounter{table}{0}
\setcounter{equation}{0}
\setcounter{page}{1} 

\begin{center}
\section*{Supplementary Materials for\\ \scititle}

Umang~Agarwal$^{\dagger}$,
Erki~Metsanurk$^{\dagger}$,
Zhijiang~Chen,
Ling~Wang,
Mungo~Frost,
Nicholas~J.~Hartley,\\
Fuhao~Ji,
Silvia~Pandolfi,
Alexander~H.~Reid,
Peihao~Sun,
Xiaozhe~Shen,
Yongqiang~Wang,\\
Xijie~Wang,
Siegfried~Glenzer,
Alfredo~A.~Correa,
Artur~Tamm$^{\ast}$,
Mianzhen~Mo$^{\ast\ast}$

\small$^\ast$Corresponding author. Email: artur.tamm@ut.ee\\
\small$^{\ast\ast}$Corresponding author. Email: mmo09@slac.stanford.edu\\
\small$^\dagger$These authors contributed equally to this work.

\end{center}

\subsubsection*{This PDF file includes:}
Materials and Methods\\
Supplementary Text\\
Figures S1 to S11\\
Table S1\\

\newpage

\subsection*{Materials and Methods}

\subsubsection*{Experimental Details}
Our UEDS experiments were performed at the MeV-UED instrument of the Linac Coherent Light Source (LCLS) user facility at SLAC National Accelerator Laboratory~\cite{Weathersby2015}.
MeV electron pulses were generated by an LCLS-type photocathode radio-frequency (RF) gun and focused onto the sample with a spot diameter of $\sim$100~$\mu$m, a bunch charge of $\sim$2~fC, and a pulse duration of $\sim$100~fs [full width at half maximum (FWHM)].
The diffraction patterns were recorded \(\sim\)3.2~m downstream of the sample using a detector comprising a P43 phosphor screen, a lens system, and an electron-multiplying charge-coupled device (EMCCD) camera (Andor iXon Ultra 888).
A small aperture at the center of the phosphor screen allowed the direct electron beam to pass through, preventing saturation of the detector images.

The sample was photoexcited using 400~nm, 70~fs (FWHM) laser pulses with a fluence of $\sim$5\(~\mathrm{mJ/cm^2}\) and a spot diameter of $\sim$300~$\mu$m (FWHM).
Spatial overlap between the optical pump and electron probe was established using fluorescence and scattered light from a thin YAG screen placed at the sample position.
The pump-probe measurements were performed at a repetition rate of 360~Hz.
At each time delay, 120 diffraction patterns were acquired with 20~s exposures and averaged, corresponding to a total of 864,000 electron pulses, to achieve a high signal-to-noise ratio in the diffuse scattering signal.

The sample was a free-standing, 50~nm-thick, (001)-oriented single-crystal tungsten film implanted with 20~keV helium ions to a fluence of $1.5 \cdot 10^{16}~\mathrm{ions}/\mathrm{cm}^2$.
Helium implantation was performed at Los Alamos National Laboratory using a collimated, uniform He$^+$ beam at room temperature.
To minimize channeling effects, the ion beam was directed at an angle of $\sim7^{\circ}$ relative to the surface normal.

\subsubsection*{Calculation of the displacement damage and He concentration}
The He implantation profile and irradiation-induced displacement damage were estimated using MDRANGE~\cite{Nordlund1995}.
In this approach, interactions between the incident ion and lattice atoms are included, whereas interactions among lattice atoms are neglected.
This allows the simulation to be restricted to the region surrounding the moving ion, substantially reducing the computational cost compared with conventional molecular dynamics (MD) simulations.
The W--He interactions were described using the ZBL potential with a cutoff of 3.5~Å.

Each He ion was assigned an initial energy of 20~keV and a polar angle of $7^{\circ}$ relative to the (001) surface normal, with its initial position randomly selected 3~Å above the surface.
The moving simulation box contained 3x3x3 conventional unit cells, with the W atomic positions randomized according to the thermal distribution at 300~K.
Electronic stopping for He was obtained from SRIM 2013~\cite{Ziegler2010}.
Displacement damage was estimated using the modified Kinchin-Pease model~\cite{Norgett1975}, assuming a displacement threshold energy of 90~eV.

\subsubsection*{Estimation of the initial peak electronic and final equilibrium temperatures}
The initial peak electronic temperature and the final equilibrium lattice temperature following laser excitation were estimated from the measured attenuation of diffraction peak intensities.
The former information served as an initial condition for the MD simulations used to model the nonequilibrium processes investigated in this work.

The attenuation of diffraction peak intensities due to thermal atomic motion is described by the Debye--Waller factor,
\begin{equation}
    D=\exp\left(-\frac{1}{3}Q^2\langle u^2\rangle\right),
    \label{eq:DWF}
\end{equation}
where $Q$ is the magnitude of the scattering vector and $\langle u^2\rangle$ is the atomic mean-square displacement.
For a cubic crystal in thermal equilibrium, the temperature dependence of $\langle u^2\rangle$ is given by the Debye model~\cite{Debye1914},
\begin{equation}
    \langle u^2\rangle=\frac{9\hbar^2}{Mk_B\Theta_D}
    \left[\frac{1}{4}+\left(\frac{T_i}{\Theta_D}\right)^2
    \int_0^{\Theta_D/T_i}\frac{x}{\exp(x)-1}\,dx\right],
    \label{eq:RMS}
\end{equation}
where $M$ is the atomic mass, $k_B$ is the Boltzmann constant, $\hbar$ is the reduced Planck constant, and $\Theta_D$ is the Debye temperature (\(312~\mathrm{K}\) for W).

The lattice temperature entering Eq.~\ref{eq:RMS} was calculated using two-temperature model (TTM) simulation which describes the energy exchange between electrons and ions under thermal non-equilibrium conditions.
As the electron mean free path in W (\(33~\mathrm{nm}\))~\cite{Steinhogl2005} is comparable to the film thickness, rapid redistribution of the absorbed laser energy by excited electrons is expected to result in approximately uniform heating across the film thickness.
Under this approximation, spatial heat conduction was neglected, and the TTM equations reduce to
\begin{equation}
    C_e(T_e)\frac{dT_e}{dt}=-G_{ei}(T_e-T_i)+S(t),
    \label{eq:TTM_e}
\end{equation}
\begin{equation}
    C_i(T_i)\frac{dT_i}{dt}=G_{ei}(T_e-T_i),
    \label{eq:TTM_i}
\end{equation}
where $T_e$ and $T_i$ are the electronic and ionic temperatures, $C_e$ and $C_i$ are their respective volumetric heat capacities, and $G_{ei}$ is the electron--phonon coupling strength.
The electronic heat capacity and coupling strength were the same as those used in our previous study of pure W~\cite{Mo2024}, whereas the ionic heat capacity was taken from Bergman et al.~\cite{Bergman2011}.
Energy deposition by the laser was represented by a Gaussian source term $S(t)$ with a full width at half maximum of \(70~\mathrm{fs}\).

We varied the source term until the normalized diffraction peak intensities calculated using Eqs.~\ref{eq:DWF} to \ref{eq:TTM_i} reproduced the measured late-time values (fig.~\ref{fig:TTM-DWF}A).
The comparison was restricted to late delays because the phonon populations remain out of thermal equilibrium for several picoseconds after laser excitation.
For W--He, this analysis yielded an equilibrium lattice temperature of approximately \(385~\mathrm{K}\) and a peak electronic temperature of approximately \(2000~\mathrm{K}\) (fig.~\ref{fig:TTM-DWF}B).

\subsubsection*{Phonon spectral energy density}
The phonon spectral energy density was calculated from the magnitude squares of the Fourier transform of the atomic velocities~\cite{Larkin2012} of the system with $1.5~\mathrm{at.\%}$ vacancies projected onto pure crystal normal modes (plane waves). 
The spectra were averaged over 10 molecular dynamics simulations of 32x32x32 supercell at 300~K equilibrium. 
Each run lasted 600~ps and the velocities were saved every 40~fs. 
This resulted in the frequency spectrum up to 12.5~THz with a resolution of 8.3e-5~THz. 
For the continuous spectrum, a Lorentzian function was fitted at each discrete symmetry-averaged q, a total of 32 points on the 100 and 111 lines and 16 on the 110 line. 
On the 100 and 111 lines where the transverse acoustic modes are degenerate, the linewidths were additionally averaged. 
The resulting center frequencies, linewidths and energy scalings were low-pass filtered and Fourier-interpolated on a dense grid for each of the symmetry lines.

\subsubsection*{UEDS simulations and defect configurations}
We modeled the pump--probe experiment using classical molecular dynamics with electron--phonon coupling described by the Langevin dynamics-based EPH model~\cite{Tamm2018}.
In this model, the electrons are treated as a space- and time-dependent thermal bath that interacts with atomic motion through spatially correlated friction and stochastic forces.
Analogous to the role of second-order interatomic force constants in phonon dispersion, these spatial correlations give rise to wavevector-dependent electron--phonon coupling.
The model thus enables simulations of ultrafast processes involving mode-dependent energy exchange between electrons and phonons.

The simulations were performed using LAMMPS~\cite{LAMMPS}, for which our reference implementation of the EPH model is available as a user-installable add-on~\cite{usereph2018}.
The methodology and parameterizations, such as the interatomic potential, electronic heat capacity and electron--phonon coupling strength were the same as our previous work on pure W~\cite{Mo2024}.

The simulation cell consisted of $32^3$ conventional BCC unit cells with a lattice parameter of \(3.1652~\text{\AA}\) and periodic boundary conditions.
The cell contained 65,536 atoms for pure W, whereas the number of atoms varied between defect-containing systems.
For each nominal defect concentration, the numbers of vacancies and He atoms in individual simulations were drawn from Poisson distributions with means corresponding to the specified concentrations.
Vacancies were introduced at randomly selected W lattice sites and subsequently populated randomly with He atoms.
Thus, the defect concentrations fluctuated about their nominal values, and the spatial arrangement of defects varied between simulations.

\paragraph*{Laser-excitation simulations.}
To reproduce the pump--probe experiments, each system was initialized at \(300~\mathrm{K}\) and equilibrated for \(200~\mathrm{ps}\).
Independent initial conditions were generated by sampling atomic positions and velocities from the canonical ensemble at this temperature, accounting for the phonon dispersion.
Laser excitation was then modeled as an instantaneous increase in the electronic temperature, leaving the ions initially at \(300~\mathrm{K}\).
This approximation is justified by the short laser pulse duration relative to the picosecond electron--phonon energy-transfer timescale.

The simulations shown in Figs.~\ref{fig3} and~\ref{fig4} used initial electronic temperatures of \(3000~\mathrm{K}\) for pure W and \(2000~\mathrm{K}\) for W--He. 
We also simulated pure W at \(2000~\mathrm{K}\) to test the effect of excitation strength (fig.~\ref{fig:3000_vs_2000_excitation}).

Electron diffraction patterns were calculated every 0.1~ps along the 001, 010, and 100 zone axes, without sample rotation, using the LAMMPS electron diffraction package~\cite{Coleman2013}.
Due to the limited reciprocal space resolution of the supercell and the wavelength of the 3.7~MeV electrons, the sampled Ewald sphere was flat in the presented region.
The final diffraction patterns were averaged over the three symmetry-equivalent zone axes and 200 independent simulations. 
The final 100~ps of the equilibration runs provided the room-temperature reference patterns.

\paragraph*{Single-mode excitation simulations.}
To isolate defect-mediated phonon scattering, we performed separate EPH-MD simulations without laser excitation. 
Both electrons and ions were initially at 0~K, except for a selectively excited longitudinal H-point mode along [100] direction. 
The displacement and velocity of this mode were sampled from a canonical distribution, with the excitation energy chosen to yield an average lattice temperature of 10~K after thermalization.

The single-mode dynamics in W-1.5\%vac were compared with corresponding pure-W simulations. 
Because the directional excitation breaks the equivalence of the zone axes, diffraction patterns were calculated only along the 001 zone axis and averaged over 512 independent simulations.

\subsubsection*{Normalization and statistical uncertainties of diffuse intensity transients}
The time-dependent diffuse intensity changes, $\Delta I_D(Q,\Delta t)$, were averaged over $\pm0.1$ reciprocal lattice units along each path, corresponding to 21 experimental or 7 simulation grid points. 
To compare the dynamics independently of excitation amplitude, each transient was normalized to its mean late-time intensity, evaluated at 20 and 50~ps for experiments and over $\Delta t\geq20$~ps for simulations.

For the experimental data, intensities were averaged over the selected $Q$ points within each equivalent line cut and subsequently averaged across the line cuts. 
The standard error of the mean (SEM) was calculated at each delay as the sample standard deviation across the $Q$-averaged line cuts divided by the square root of their number. 
For the simulations, the SEM was estimated from the temporal standard deviation of the normalized, $Q$-averaged intensity at $\Delta t\geq50$ ps, when the phonon populations had approximately equilibrated. 
Assuming approximately stationary statistical fluctuations, this estimate was applied to all delays.

\subsubsection*{Lattice thermal conductivity calculations}
Lattice thermal conductivities were calculated with equilibrium Green-Kubo approach~\cite{Zwanzig1964}. 
The heat currents in x, y and z directions were sampled using LAMMPS (compute heat/flux)~\cite{LAMMPS} in a 12x12x12 supercell every 50~fs for 4~ns. 
The heat current autocorrelation functions were averaged over 20 simulations and the three directions. 
In order to make a direct comparison possible, the positions of vacancies remained the same whether He was included or not.

\subsection*{Supplementary Text}

\subsubsection*{Irradiation damage and defect concentrations}
\begin{figure}[ht!]
\centering
\includegraphics[width=0.7\linewidth]{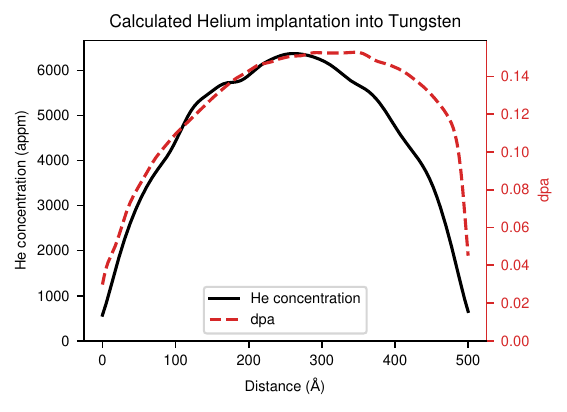}
\caption{\textbf{Calculated displacement damage and He concentration in thin film W.} The profiles were calculated for a 50~nm-thick tungsten film implanted with 20~keV He ions to a fluence of $1.5 \times 10^{16}~\mathrm{ions/cm^2}$. Displacement damage was estimated using the modified Kinchin--Pease model with collision energies from MDRANGE.}
\label{fig:DPA_Sim}
\end{figure}

The calculated damage profiles (fig.~\ref{fig:DPA_Sim}) indicate that most 20~keV He ions pass through the thin tungsten film, limiting the peak retained He concentration to $0.6~\mathrm{at.\%}$. 
The initial displacement damage ranges from 0.05 to 0.15 dpa, but the residual damage is expected to be substantially lower due to vacancy--interstitial recombination. 
The remaining W self-interstitial atoms are highly mobile~\cite{Zhou2013-ri, Chen2019-ny} and can aggregate into clusters~\cite{Boisse2014-og}, most of which migrate to the film's free surfaces~\cite{Duan2018-hz}.
Mobile interstitial He atoms, in contrast, are likely to bind to surviving monovacancies and small vacancy clusters~\cite{Becquart2007-sj}, becoming immobilized~\cite{Perez2017-bh}.
The relatively low He-to-vacancy ratios expected here favor the formation of stable, dispersed, low-pressure He--vacancy complexes.

\begin{figure}[ht!]
  \centering
    \includegraphics{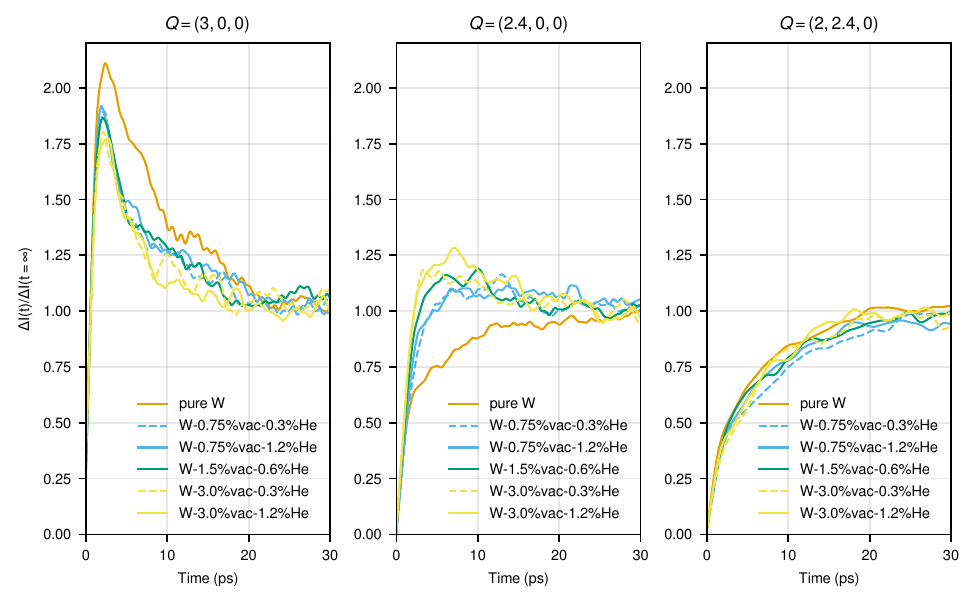}
  \caption{\textbf{Dependence of the simulated excitation dynamics on different vacancy and helium concentrations.} The simulations were done as described in \cite{methods}, with the exception of the initial electronic temperature being 3000~K.}
  \label{fig:different_concentration_excitations}
\end{figure}

\begin{figure}[ht!]
\centering
\includegraphics[width=\linewidth]{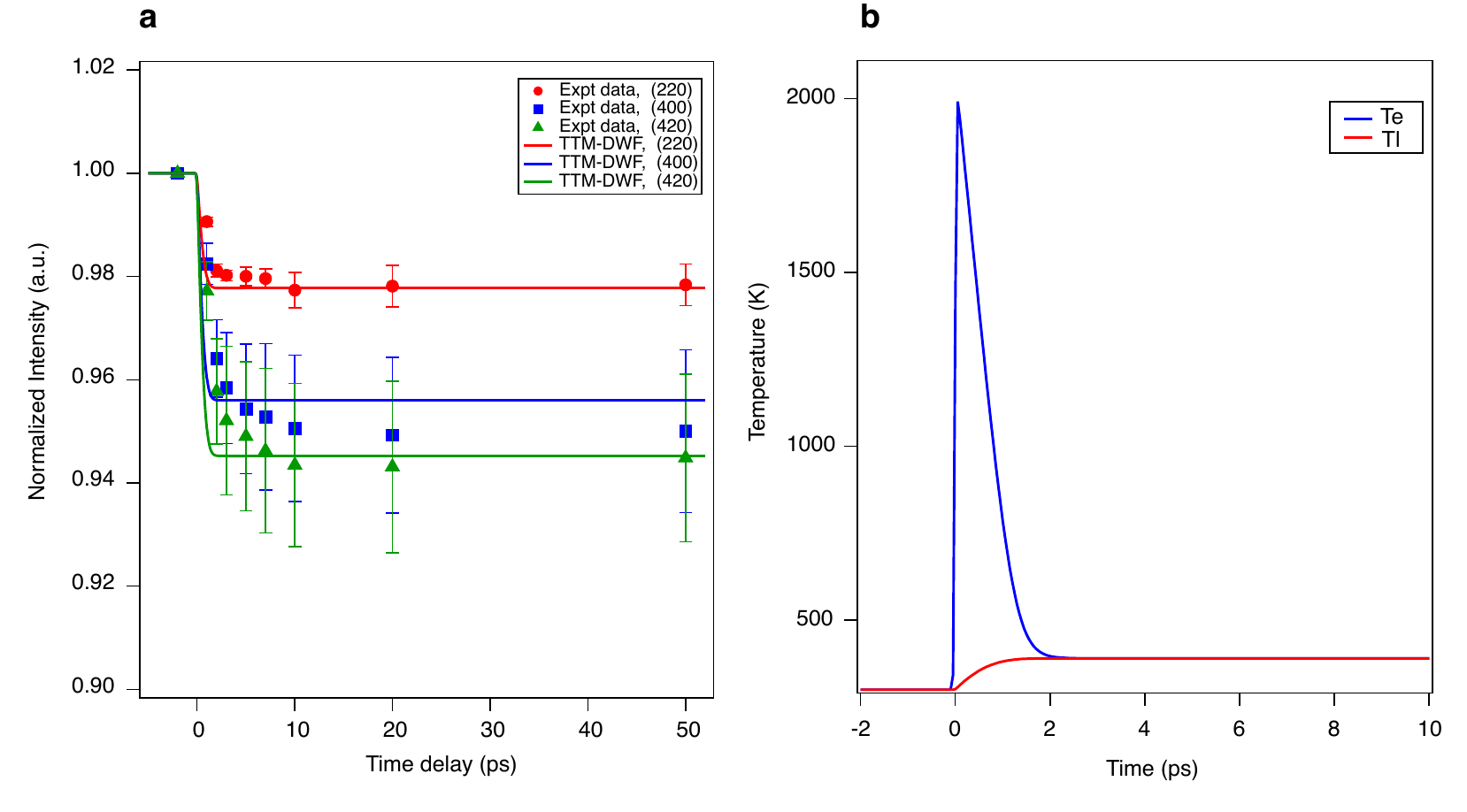}
\caption{\textbf{Estimation of lattice and peak electronic temperatures in W--He.}
\textbf{(A)} Time evolution of the normalized intensities of the (220), (400), and (420) diffraction peaks following laser excitation. Symbols represent experimental data, and solid lines represent intensities calculated from the Debye--Waller factor using the lattice temperature obtained from the two-temperature model (TTM). All intensities are normalized to their respective values before laser excitation. Error bars indicate one standard deviation.
\textbf{(B)} Corresponding time evolution of the electronic ($T_e$) and lattice ($T_i$) temperatures calculated using the TTM. The peak electronic temperature and equilibrium lattice temperature are approximately \(2000~\mathrm{K}\) and \(385~\mathrm{K}\), respectively.}
\label{fig:TTM-DWF}
\end{figure}

To assess the sensitivity to the residual defect population, we simulated the laser-induced response for several plausible He and vacancy concentrations. 
The calculated diffuse scattering dynamics exhibited only modest quantitative differences, with no changes in their qualitative behavior or our conclusions (fig.~\ref{fig:different_concentration_excitations}). 
We therefore adopted baseline concentrations of $0.6~\mathrm{at.\%}$ He and $1.5~\mathrm{at.\%}$ vacancies. 

\subsubsection*{Effect of excitation strength on diffuse scattering dynamics}
\begin{figure}[htp!]
\includegraphics[width=\textwidth]{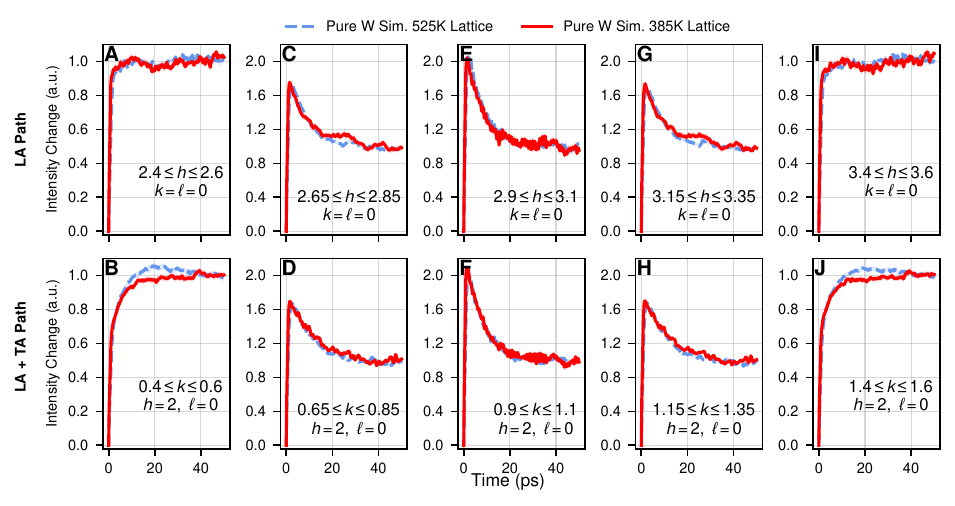}
\caption{\textbf{Pure-W simulations at different excitation levels.}
Simulated $\Delta I_D(Q,\Delta t)$ for final lattice temperatures of $525\,\mathrm{K}$ (dashed blue) and $385\,\mathrm{K}$ (solid red).
All transients are normalized to their respective mean late-time intensities. Shaded bands indicate the estimated standard error of the mean~\cite{methods}.
Both simulations use the SNAP W--W potential.
\textbf{(A, C, E, G, and I)} Transients averaged over the indicated $h$ intervals along the LA path, $Q=(h,0,0)$.
\textbf{(B, D, F, H, and J)} Corresponding transients averaged over the indicated $k$ intervals along the TA+LA path, $Q=(2,k,0)$. The intervals in (E) and (F) are centered on $\mathrm{H}_{300}$ and $\mathrm{H}_{210}$, respectively.}
\label{fig_e2}
\label{fig:3000_vs_2000_excitation}
\end{figure}

The W--He film absorbed less optical energy than pure W, possibly due to irradiation-induced surface modifications, resulting in a lower estimated peak lattice temperature (\(385~\mathrm{K}\) versus \(525~\mathrm{K}\)). 
To evaluate the effect of this difference, we simulated the diffuse scattering dynamics of pure W at both excitation levels. 
The simulated responses overlap when normalized to their respective equilibrium intensities, indicating that excitation strength does not affect the qualitative temporal dynamics (fig.~\ref{fig:3000_vs_2000_excitation}).
This agreement supports comparing the experimental W--He and pure-W signals using either independent amplitude scaling factors or normalization to their respective equilibrium intensities. 
Differences in the resulting temporal dynamics can therefore be attributed primarily to He-irradiation-induced defects.

\subsubsection*{Estimate of Sample Rotation}
For the (001)-oriented tungsten film, the nominal scattering geometry samples the (001) plane in reciprocal space.
A small residual sample tilt about an axis nearly parallel to [100] displaces the wavevectors sampled along the perpendicular direction away from this plane, giving rise to asymmetries in both the diffraction intensities and diffuse scattering dynamics.

\begin{figure}[t]
\centering
\includegraphics[width=\linewidth]{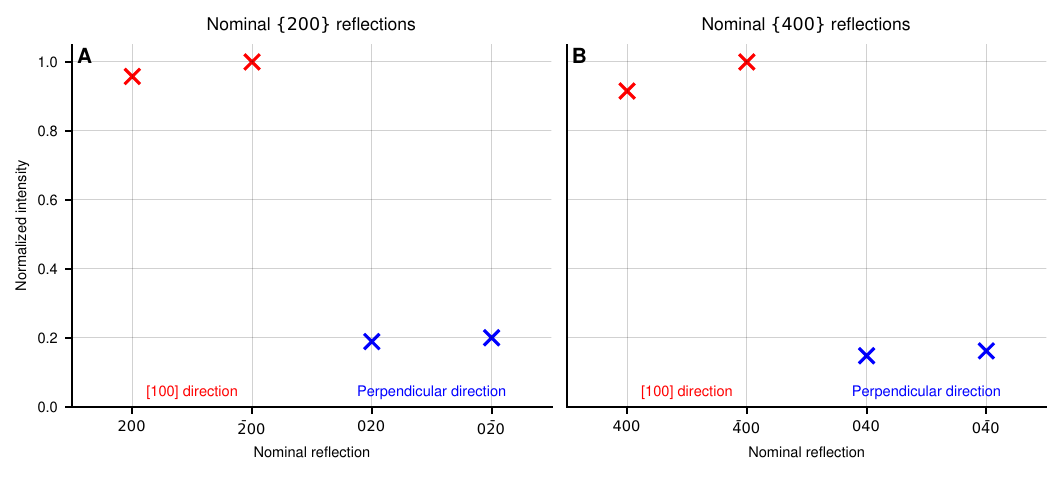}
\caption{\textbf{Diffraction intensity asymmetry associated with residual sample tilt.}
Measured intensities near the nominal $\{200\}$ (\textbf{A}) and $\{400\}$ (\textbf{B}) reflections along [100] and the perpendicular direction.
Intensities in each panel are normalized to their respective maximum values.}
\label{fig:supp_same_order_intensity}
\end{figure}

To estimate the out-of-plane displacement, we compared the measured intensities associated with symmetry-equivalent reflections along [100] and the perpendicular direction.
Although the tilt displaces the latter reflections away from the Ewald sphere, their broadened intensity profiles remain detectable owing to the finite film thickness and experimental momentum resolution.
The measured intensities associated with the $\{200\}$ reflections along [100] are approximately 5.3 times those along the perpendicular direction (fig.~\ref{fig:supp_same_order_intensity}).
Assuming that the former are sampled near their Bragg condition, this intensity ratio provides an estimate of the out-of-plane displacement along the perpendicular direction.

\begin{figure}[t]
\centering
\includegraphics[width=0.75\linewidth]{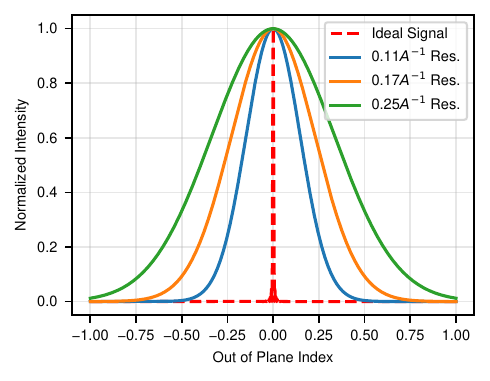}
\caption{\textbf{Out-of-plane resolution estimate.}
Calculated normalized intensity as a function of out-of-plane reciprocal-lattice coordinate \(\eta\). The dashed curve is the ideal finite-thickness profile for \(N=158\) unit cells. Solid curves show the same profile after convolution with Gaussian out-of-plane resolutions of \(0.11\), \(0.17\), and \(0.25~\text{\AA}^{-1}\).}
\label{fig:supp_instrument_resolution}
\end{figure}

We calculated the finite-thickness diffraction profile as
\begin{equation}
    I_0(\eta) \propto
    \left|
    \frac{\sin(N\pi\eta)}{\sin(\pi\eta)}
    \right|^2
    \left|1+\exp(i\pi\eta)\right|^2 ,
\end{equation}
where $\eta$ is the out-of-plane reciprocal-lattice coordinate along [001] and $N=158$ is the number of unit cells through the film thickness.
To account for the experimental momentum resolution, this profile was convolved with a Gaussian,
\begin{equation}
    I_{\mathrm{meas}}(\eta)
    =
    I_0(\eta)
    \ast
    \exp\left[-\frac{\eta^2}{2\sigma_\eta^2}\right] ,
\end{equation}
where $\sigma_\eta$ is the standard deviation of the out-of-plane resolution in reciprocal-lattice units.
For an instrumental resolution of $0.17~\text{\AA}^{-1}$, applied in addition to the sample resolution, the convolved intensity falls to approximately $1/5.3$ of its maximum at $|\eta|\simeq0.4$ (fig.~\ref{fig:supp_instrument_resolution}).

\begin{figure}[t]
\centering
\includegraphics[width=0.70\linewidth]{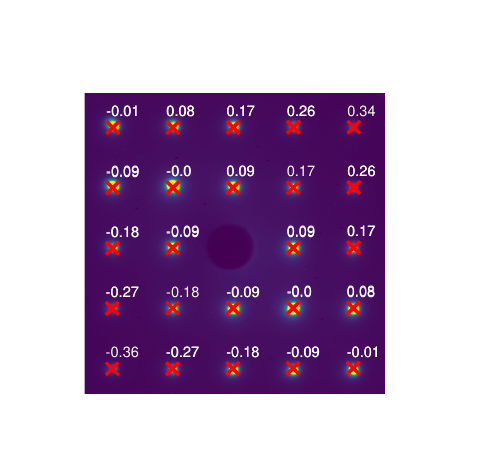}
\caption{\textbf{Representative simulation of residual sample tilt.}
Overlay of simulated reciprocal-lattice peak positions on the experimental diffraction pattern. Red crosses mark calculated peak positions, and the labels indicate the corresponding out-of-plane reciprocal-lattice coordinate \(\eta\) along [001]. A representative rotation of approximately \(5^\circ\) about an axis nearly parallel to [100] yields \(|\eta|\sim0.2\)--\(0.4\) for peaks along the perpendicular direction, consistent with the estimate based on the intensity ratio and instrumental resolution.}
\label{fig:supp_geometry_overlap}
\end{figure}

A representative geometric simulation confirms that such a displacement is consistent with a small sample rotation.
Rotating the reciprocal lattice by approximately $5^\circ$ about an axis nearly parallel to [100] reproduces the observed diffraction peak arrangement and yields out-of-plane coordinates of $|\eta|\sim0.2$--$0.4$ for wavevectors sampled near the reflections along the perpendicular direction (fig.~\ref{fig:supp_geometry_overlap}).
The value of $5^\circ$ is not intended as an exact determination of the sample orientation, but as an order-of-magnitude estimate showing that a small tilt can produce substantial deviations from the nominal (001) plane and account for the observed intensity asymmetry.

\begin{figure}[t]
\centering
\includegraphics[width=\linewidth]{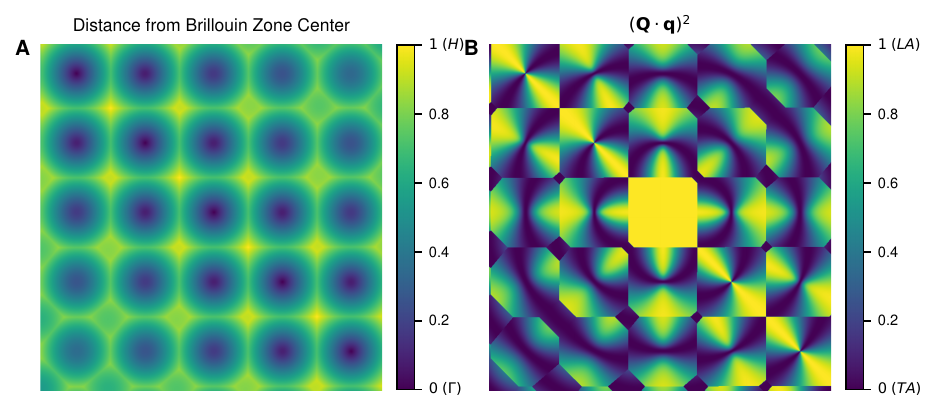}
\caption{\textbf{Reduced-zone coordinates and polarization sensitivity.}
\textbf{(A)} Normalized distance of each detector pixel from the nearest Brillouin-zone centre, where 0 corresponds to \(\Gamma\) and 1 corresponds to the zone-boundary \(H\) point.
\textbf{(B)} Normalized longitudinal weighting \([(\mathbf Q\cdot\mathbf q)/(|\mathbf Q||\mathbf q|)]^2\).}
\label{fig:supp_bz_polarization}
\end{figure}

\begin{figure}[ht!]
\centering
\includegraphics{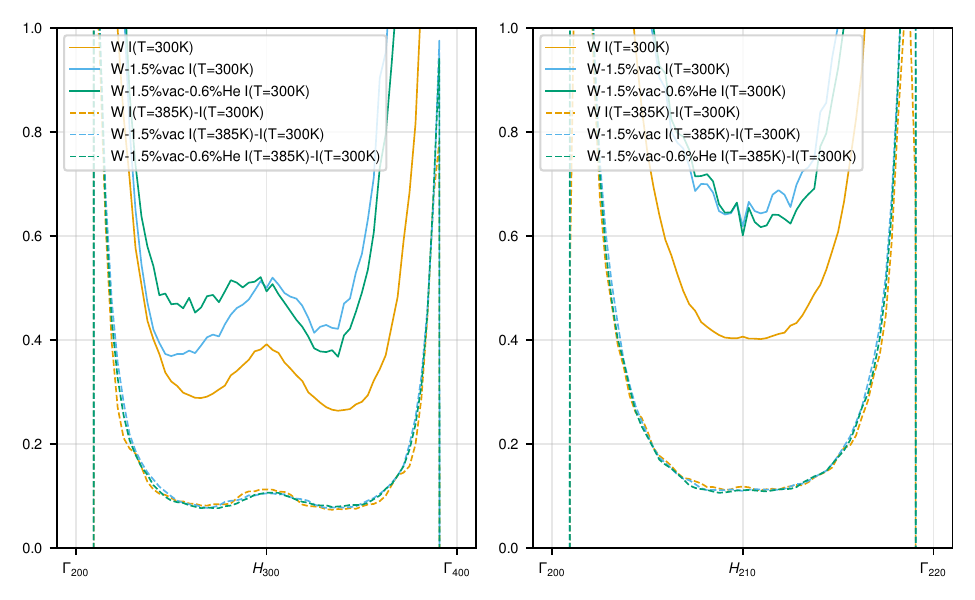}
\caption{\textbf{Thermal diffuse scattering intensity changes compared to absolute intensities.} The solid lines show the relatively large TDS variation with the addition of defects. The dashed lines indicate, however, that over moderate temperature changes the TDS intensity changes display negligible dependence on the presence of defects. Therefore the intensity delta mainly reflects the change in phonon populations.}
\label{fig:i_vs_delta_i}
\end{figure}

\begin{figure}[ht!]
\centering
\includegraphics{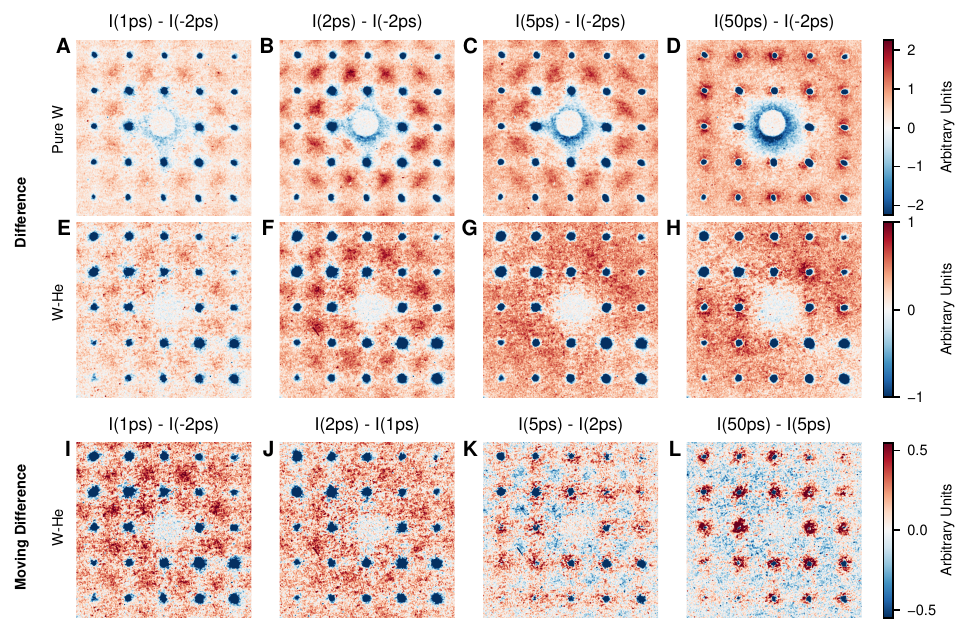}
\caption{\textbf{Full experimental intensity difference patterns for pure W and W--He.}
(\textbf{A} to \textbf{H}) Total intensity difference patterns and (\textbf{I} to \textbf{L}) moving-difference patterns corresponding to Fig.~\ref{fig3}, shown without the simulated counterparts.
The asymmetry in the H-point intensity decay in W--He is particularly evident in (\textbf{K}) and (\textbf{L}).}
\label{fig:experiment_combined_differentialimage}
\end{figure}

\begin{figure}[htp!]
\centering
\includegraphics{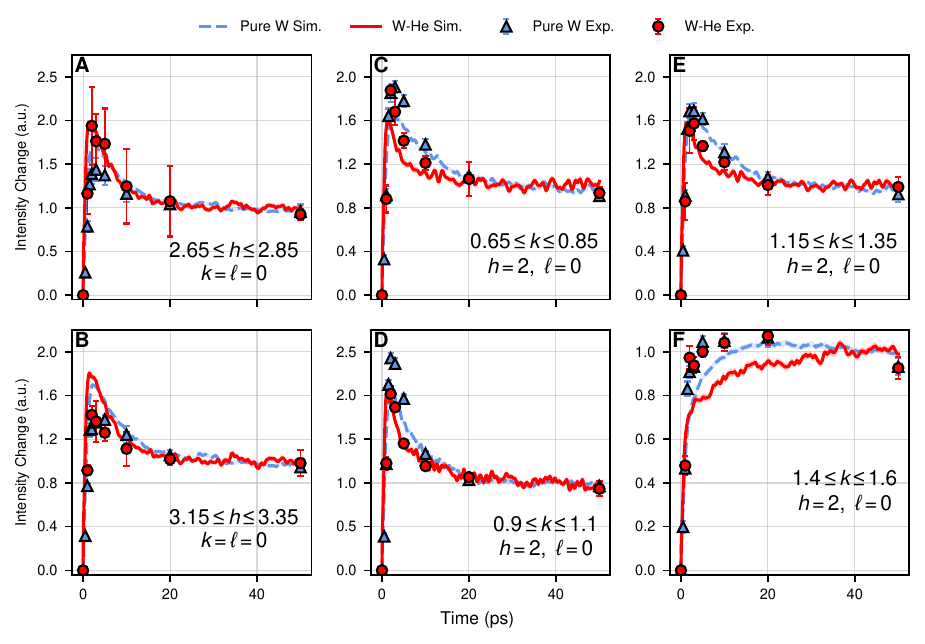}
\caption{\textbf{Time-resolved diffuse intensity over additional wavevector intervals.}
\textbf{(A and B)} Measured (symbols) and simulated (lines) $\Delta I_D(Q,\Delta t)$ in pure W (blue) and W--He (red), averaged over the indicated $h$ intervals along the LA path, $Q=(h,0,0)$.
All transients are normalized to their respective mean late-time intensities.
Error bars and shaded bands represent experimental and estimated simulation standard errors of the mean, respectively~\cite{methods}.
W--He simulations use the SNAP W--W potential with $1.5~\mathrm{at.\%}$ vacancies and $0.6~\mathrm{at.\%}$ He.
\textbf{(C to F)} Corresponding transients averaged over the indicated $k$ intervals along the TA+LA path, $Q=(2,k,0)$. The interval in (D) is centered on $\mathrm{H}_{210}$.}
\label{fig:extra_points_time_resolved_diffuse_intensity}
\end{figure}

The consequences of this tilt for diffuse scattering are illustrated by the reduced-zone and polarization maps in fig.~\ref{fig:supp_bz_polarization}.
Along the perpendicular direction, the out-of-plane displacement changes the reduced wavevectors sampled and alters the relative sensitivity to longitudinal and transverse phonons.
Such displacements are particularly consequential in tungsten, where nonequilibrium phonon dynamics depend strongly on both wavevector and branch.
An out-of-plane displacement can therefore lead to a different apparent time dependence by mixing phonons with distinct frequencies, polarizations, electron--phonon coupling strengths, and relaxation pathways.
This provides a possible explanation for the weaker decay near the nominal H point along the perpendicular direction (fig.~\ref{fig:experiment_combined_differentialimage}K and L).
We therefore restrict the quantitative comparison between W--He and pure W to the marked lineouts along [100] (Fig.~\ref{fig1}B), which remain closest to the (001) plane.

\subsubsection*{Defect-limited lattice thermal conductivity}
The defect-induced overshoot in the mid-$\Gamma$--H LA phonon population provides a stringent dynamical test of the SNAP W--W interatomic model. 
We therefore used the same validated model to quantify the macroscopic effect of defects through the equilibrium lattice thermal conductivity, $\kappa_{\mathrm{L}}$, of pure W and W--He defect configurations (table~\ref{tab:ltc}). 
For pure W, the phonon--phonon limited $\kappa_{\mathrm{L}}=170\pm17~\mathrm{Wm^{-1}K^{-1}}$ agrees well with previous first-principles calculations and recent machine-learning potential MD results~\cite{Cao2025}. 
It is also substantially larger than values obtained using commonly applied EAM/Finnis--Sinclair-type W potentials, which have excessive intrinsic phonon--phonon damping and typically give $\kappa_{\mathrm{L}}\approx15$--$17~\mathrm{Wm^{-1}K^{-1}}$ for pure W~\cite{Fu2012,Hu2017}. 
When electron--phonon scattering is included, the calculated $\kappa_{\mathrm{L}}$ is reduced to $\kappa_{\mathrm{L}}=61\pm4~\mathrm{Wm^{-1}K^{-1}}$, consistent with first-principles calculations that include this scattering channel.

The addition of irradiation-induced defects strongly suppresses lattice heat transport. 
For the representative structure containing $1.5~\mathrm{at.\%}$ vacancies, $\kappa_{\mathrm{L}}$ decreases by about a factor of 23 in the absence of explicit electron--phonon scattering. 
Comparison between vacancy-only and W--He configurations shows that most of the conductivity reduction arises from vacancies and vacancy clusters, whereas retained He atoms at the concentrations considered here have only a secondary effect. 
The linewidth analysis gives a microscopic consistency check on this conductivity suppression. 
Excluding electron--phonon scattering, the calculated phonon linewidths in the $1.5~\mathrm{at.\%}$ vacancy structure are, on average, about 17 times larger than in pure W, consistent with the large reduction of $\kappa_{\mathrm{L}}$, although the factors need not match because $\kappa_{\mathrm{L}}$ weights modes by their heat-carrying contribution. 
For example, at H, the estimated full width at half maximum increases from $4.6~\mathrm{GHz}$ in pure W~\cite{Mo2024} to $70~\mathrm{GHz}$ in the vacancy-containing structure.

\newpage

\clearpage

\clearpage
\begin{table}[ht]
\centering
\caption{
    \textbf{Lattice thermal conductivity in tungsten with various defect concentrations at 300~K.} The calculations of $\kappa_{\mathrm{pp}}$  used only the interatomic potential whereas $\kappa_{\mathrm{pp+ep}}$ added electron--phonon scattering using the EPH model.
    All values of $\kappa$ are in W/m/K. Isotope scattering was not used. Uncertainty is given as one standard deviation.
}\label{tab:ltc}
\begin{tabular}{cccc} 
\hline
 {Vac \%} & {He \%} & {$\kappa_{\mathrm{pp}}$} & {$\kappa_{\mathrm{pp+ep}}$} \\ 
 \hline
 $0.0$ & $0.0$ & $170 \pm 17$ & $61 \pm 4$ \\ 
 $1.5$ & $0.0$ & $7.4 \pm 0.2$ & $6.7 \pm 0.1$ \\ 
 $1.5$ & $0.6$ & $7.7 \pm 0.2$ & $7.1 \pm 0.2$ \\
 $3.0$ & $0.0$ & $4.0 \pm 0.1$ & $3.7 \pm 0.1$ \\
 $3.0$ & $1.2$ & $4.3 \pm 0.1$ & $4.2 \pm 0.1$ \\
 \hline
\end{tabular}
\end{table}

\end{document}